\documentclass[11pt]{article}
\usepackage[margin=1.25in]{geometry}
\usepackage{lmodern}
\usepackage[T1]{fontenc}
\usepackage{amsmath,amssymb,amsthm,mathtools}
\usepackage{booktabs,graphicx,float}
\usepackage{enumitem,setspace,natbib}
\usepackage[expansion=false]{microtype}
\usepackage{hyperref}
\allowdisplaybreaks
\newtheorem{assumption}{Assumption}
\newtheorem{theorem}{Theorem}
\newtheorem{lemma}{Lemma}
\newtheorem{corollary}{Corollary}
\newtheorem{proposition}{Proposition}
\theoremstyle{definition}
\newtheorem{definition}{Definition}

\newcommand{\E}{\mathbb E}
\newcommand{\Prb}{\mathbb P}
\newcommand{\diam}{\operatorname{diam}}
\newcommand{\Var}{\operatorname{Var}}
\newcommand{\low}{\underline s}
\newcommand{\upp}{\bar s}
\hypersetup{hidelinks,pdftitle={Identification Contacts: Inference on Policy Effects with Discrete Outcomes},pdfauthor={Ulrich Hounyo}}

\title{\textbf{Identification Contacts:}\\
Inference on Policy Effects with Discrete Outcomes}
\author{Ulrich Hounyo\thanks{Department of Economics, University at Albany, State University of New York, Albany, NY 12222, USA. E-mail: \texttt{khounyo@albany.edu}.}}
\date{\today}

\begin{document}
\begingroup\setstretch{1.0}\maketitle\endgroup
\begin{spacing}{1.15}
\begin{abstract}
\noindent When outcomes are discrete, difference-in-differences comparisons often identify only bounds on a policy effect. These bounds can be discontinuous, in that a small change in a control group's outcome rate can move the identified range from uninformative to a single point. We call such points identification contacts. Near a contact, no estimator of the range is uniformly consistent, and any valid confidence interval must be about as wide as the ranges on both sides combined. The sign of the effect can nevertheless be learned when past data show a benefit just below the contact, and no uniformly valid test can do so otherwise. We propose a closed-form confidence interval whose width asymptotically attains this bound, and a simple test for the sign. In 2018, uninsured rates in Texas and Mississippi placed Louisiana's Medicaid expansion near a contact; by 2019, survey microdata support a reduction in Louisiana's uninsured rate.
\end{abstract}
\end{spacing}

\section{Introduction}
Louisiana expanded Medicaid in July 2016, while its neighbors Texas and Mississippi did not. How much did the expansion reduce the share of Louisiana residents without health insurance?

A natural way to answer this question uses the history of the three states. In each pre-expansion year of the published tables, a higher average uninsured rate in Texas and Mississippi went together with a higher rate in Louisiana. Suppose that this ordering would have persisted without the expansion. In the published tables, the 2018 control average was 14.9 percent, the same as in 2015, when Louisiana's rate was 11.9 percent. Louisiana's counterfactual rate in 2018 is then also 11.9 percent, and since its actual rate was 8.0 percent, the expansion reduced the uninsured rate by 3.9 percentage points.

\begin{figure}[!htbp]
\centering
\includegraphics[width=\linewidth]{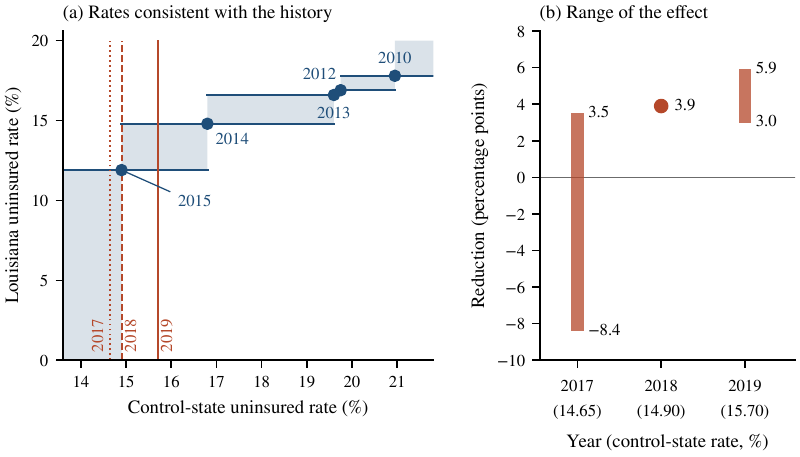}
\caption{Louisiana and the average of Texas and Mississippi. Panel (a): dots are pre-expansion years, shading marks the Louisiana rates that preserve their ordering, and vertical lines mark the control rate in 2017--2019. Panel (b): range of the reduction in Louisiana's uninsured rate, from published rates without sampling error.}
\label{fig:la}
\end{figure}

The conclusion changes as soon as we move one year in either direction. In 2017 the control average was 14.65 percent, lower than in any pre-expansion year. The earlier years then only place Louisiana's counterfactual rate between 0 and 11.9 percent, and even the sign of the effect is not identified. In 2019 the control average rose to 15.7 percent. The counterfactual then lies between 11.9 and 14.8 percent, and the reduction is at least 3.0 points. Figure~\ref{fig:la} illustrates the three cases.

The data changed little between 2017 and 2018, yet the identified set went from uninformative to a single point. The discontinuity comes from the bounds themselves. It arises whenever outcomes are discrete and a current control probability crosses one of its past values, and we call such a point an \emph{identification contact}. A survey cannot distinguish a control rate of 14.90 percent from one of 14.89 percent, although the two rates lead to very different conclusions about the effect. A narrow estimated range at such a point reflects a tie in the data, not precise identification.

The difficulty is not new. \citet{AtheyImbens2006} note that the estimated bounds need not converge when control probabilities coincide across periods. Their asymptotic theory for discrete outcomes rules out such ties, and later work keeps this restriction \citep[e.g.,][]{GutknechtLiu2026}. With several pre-treatment periods and survey data, however, near ties are common.

We establish three results. First, the problem does not lie with a particular estimator. Near a contact, every estimator of the identified range misses it by almost half the size of the jump, under some population that the data cannot tell apart from the truth, with probability at least one half in the limit. Moreover, any confidence interval with correct coverage must be about as wide as the ranges on both sides of the contact combined, even in large samples (Theorem~\ref{thm:contact}).

Second, the sign of the effect can survive at a contact. Proposition~\ref{prop:sign} shows that the effect is beneficial exactly when some earlier date had a control probability no larger than today's and a treated probability larger than today's. The boundary for the sign is thus the lowest past control probability at which the treated group was worse off than today, and it need not coincide with the contact. At a contact, a uniformly valid procedure can learn the sign if and only if the history shows a benefit just below it (Theorem~\ref{thm:learn}). This characterization is the main result of the paper.

Third, inference remains simple even though the ordering of the estimated probabilities is itself uncertain. We derive in closed form the exact range of effects over any rectangular confidence region for these probabilities. The formula involves only pairwise comparisons and applies to the whole counterfactual distribution (Theorem~\ref{thm:proj}). At a contact, the resulting interval is asymptotically as short as our lower bound allows (Proposition~\ref{prop:width}). When only the sign matters, a direct test is more powerful. The same formula shows how far the history may depart from stability before the sign is lost, and we report this margin in every application (Corollary~\ref{cor:allow}).

A difference-in-differences estimate is the obvious alternative. It always delivers a number, including in 2017, when the pre-expansion years leave the sign undetermined, and it requires the researcher to choose a base year and a scale. In one of our applications, these choices change its sign. Our bounds require neither choice, and with a binary outcome they contain the true counterfactual whenever parallel trends holds at every date on some strictly increasing scale.

We apply these tools to all states that expanded Medicaid after January 1, 2015 and no later than January 1, 2019 and that border a state without an expansion in 2019, namely Louisiana, Montana and Virginia. Using the survey's public-use microdata, the sign test supports reductions in the uninsured rate in Louisiana and Virginia after adjusting for the three states ($p=.005$ and $p=.019$). A sensitivity analysis in levels reaches the Louisiana conclusion only if trends were nearly parallel. Once sampling error is taken into account, it does not reach the Virginia one. For Montana the test is uninformative, because its 2019 control rate lies below every pre-expansion value.

\paragraph{Related literature.}
Our identifying assumption is the copula stability condition of \citet{GhanemKedagniMourifie}, who derive bounds on the counterfactual distribution for general outcomes with two periods. For discrete outcomes, their bounds coincide with those of the changes-in-changes model of \citet{AtheyImbens2006}. With several pre-treatment periods, intersecting their two-period bounds over base years gives our bounds. Theorem~\ref{thm:sharp} shows that this intersection is sharp, that the bounds at different thresholds can be attained jointly, and that the assumption becomes testable. Like these papers, we work with an assumption that does not depend on the scale of the outcome, an issue that matters for difference-in-differences \citep{RothSantAnna2023}. Our main focus, however, is inference at and near the ties that existing results exclude.

Our lower bounds rely on classical arguments based on statistically indistinguishable populations \citep{DonohoLiu1991,Dufour1997,Pfanzagl1998}. \citet{HiranoPorter2012} and \citet{FangSantos2019} study parameters that are continuous but not differentiable, whereas here the parameter itself is discontinuous. The size of the jump is a feature of the population and does not shrink with the sample, so a valid interval must cover the ranges on both sides of the contact. \citet{JentschLeucht2016} document related problems for quantiles of discrete data. \citet{KhanKomarovaNekipelov2026} show that classical estimators of discrete choice models with discrete regressors break down where the identified set changes, and they propose a consistent and locally robust alternative.

Confidence intervals for partially identified parameters go back to \citet{ImbensManski2004} and \citet{Stoye2009}. Projection of a confidence region is a standard approach, and \citet{KaidoMolinariStoye2019} show how to calibrate it. These papers, as well as the literature on moment inequalities and intersection bounds \citep{AndrewsSoares2010,RomanoShaikh2010,ChernozhukovLeeRosen2013}, work with a fixed set of restrictions. An intersection bound is a maximum over a fixed family of bounding functions, so it moves continuously with them even when the binding function changes. In our setting the family itself, the earlier dates whose control probability lies below today's, is selected by the ordering of unknown probabilities. The bound therefore jumps when today's control probability crosses a past one. One can write the lower bound as $\max_ib_i\mathbf 1\{a_i\le C_k\}$, but each term is then discontinuous in the unknown $C_k$, and intersection-bound methods take the bounding functions to be smooth in the estimated quantities. Moment-inequality methods apply to the full model but need a search over the counterfactual vector. Theorem~\ref{thm:proj} gives the exact projection in closed form, and Theorem~\ref{thm:contact} shows that no valid interval can be much narrower.

\section{Model and bounds}\label{sec:model}
\subsection{Setting}
We consider two groups, $d\in\{0,1\}$, observed over a finite set of dates. Group 1 is treated at date $t=1$, the only post-treatment date we use, and group 0 is never treated. Let $\mathcal T_0$ denote the nonempty set of earlier dates. Let $F_{td}$ be the distribution function of the observed outcome in group $d$ at date $t$, and let $F^{cf}$ be the distribution that group 1 would have had at $t=1$ without treatment. We are interested in the effect on the probability of an outcome no greater than $z$, namely $F^{cf}(z)-F_{11}(z)$. We orient outcomes so that low values are undesirable and call this difference the \emph{reduction} at $z$.

\begin{assumption}[Discrete outcomes]\label{ass:support}
At each date the control distribution has finite support, with positive probability at each support point. The untreated outcome of group 1 takes values in the control support of the same date.
\end{assumption}
Both conditions hold automatically for a binary outcome.

Let $F_{t1}^0$ denote the untreated distribution of group 1, so that $F^0_{t1}=F_{t1}$ for $t\in\mathcal T_0$ and $F^0_{11}=F^{cf}$. For a fixed weight $q\in(0,1)$, let $H_t=qF_{t0}+(1-q)F^0_{t1}$ be the distribution of the untreated outcome in the pooled population. Here $q$ is the share of group 0, held fixed over time, and no result depends on its value.

\begin{assumption}[Stability]\label{ass:stability}
There is a function $c:[0,1]\to[0,q]$ with $c(0)=0$ and $c(1)=q$ such that $c$ is strictly increasing, $u-c(u)$ is nondecreasing, and $c\{H_t(z)\}=qF_{t0}(z)$ for every date $t$ and every $z$.
\end{assumption}

Assumption~\ref{ass:stability} extends the copula stability condition of \citet{GhanemKedagniMourifie} to several dates and requires $c$ to be strictly increasing. It states that the dependence between group membership and the untreated outcome is constant over time, while the level and shape of the outcome distribution may change freely. One strictly increasing function $c$ therefore links the pooled and the control distributions at every date. The condition is not rank invariance, since individuals may change ranks over time. With a binary outcome, group 1's untreated rate is then the same nondecreasing function of group 0's rate in every year. Parallel trends at every date on a strictly increasing scale $h$ is a special case. If $h(F^0_{t1})-h(F_{t0})$ is the same at all dates, including $t=1$, the untreated rate of group 1 is an increasing function of the control rate, and Assumption~\ref{ass:stability} then follows from the proof of Theorem~\ref{thm:sharp} below. With many support points the assumption is demanding, because one function must fit every threshold at every date. Corollary~\ref{cor:allow} measures how far the history departs from it. If parallel trends holds on one scale, a difference-in-differences estimate computed on another scale need not lie within the bounds.

\subsection{Sharp bounds}
We call a control probability $F_{t0}(z)$ a \emph{rank}. The historical ranks and the corresponding treated probabilities are collected in pairs $(a_i,b_i)$, $i=1,\ldots,N$, one for each earlier date and each control support point other than the largest. We add two anchors, $(a_0,b_0)=(0,0)$ and $(a_{N+1},b_{N+1})=(1,1)$. Let $z_1<\cdots<z_K$ denote the control support at $t=1$, and set $C_k=F_{10}(z_k)$ and $f_k=F_{11}(z_k)$. For $x\in[0,1]$, define
\[
L(x)=\max_{i:\,a_i\le x}b_i,\qquad U(x)=\min_{i:\,a_i\ge x}b_i ,
\]
where $i$ ranges over $0,\ldots,N+1$, so that both sets contain an anchor.

\begin{theorem}[Sharp bounds]\label{thm:sharp}
Let Assumption~\ref{ass:support} hold. Some $c$ and some distribution $F^{cf}$ on the control support at $t=1$ satisfy Assumption~\ref{ass:stability} if and only if, for all $0\le i,j\le N+1$,
\begin{equation}\label{eq:compat}
a_i<a_j\ \Rightarrow\ b_i\le b_j,\qquad a_i=a_j\ \Rightarrow\ b_i=b_j .
\end{equation}
If \eqref{eq:compat} holds, the sharp set for $(F^{cf}(z_1),\ldots,F^{cf}(z_{K-1}))$ is
\begin{equation}\label{eq:chain}
\{(s_1,\ldots,s_{K-1}):\ L(C_k)\le s_k\le U(C_k)\ \text{for all }k,\ \ s_1\le\cdots\le s_{K-1}\}.
\end{equation}
The sharp interval for the reduction at $z_k$, $k<K$, is $I_k=[L(C_k)-f_k,\ U(C_k)-f_k]$.
\end{theorem}

With a single earlier date, the bounds at one threshold coincide with those of \citet[Theorem 1]{GhanemKedagniMourifie}. The appendix gives a self-contained proof for several earlier dates and constructs a counterfactual distribution that attains the bounds. Since $L(C_k)$ and $U(C_k)$ are nondecreasing in $k$, the lower bounds can be attained simultaneously, and so can the upper bounds.

Condition \eqref{eq:compat} can be tested as soon as there are two or more earlier dates, since a reversal in the ordering, or a tie in $a$ without a tie in $b$, contradicts stability. The condition does not involve the weight $q$. The check cannot detect a failure of stability after treatment.

\subsection{The boundary for the sign}
We say that the effect at $z_k$ is \emph{beneficial} if the lower end of $I_k$ is strictly positive.

\begin{proposition}[Lowest favorable rank]\label{prop:sign}
Let \eqref{eq:compat} hold and let $k<K$. Define
\[
a^+(f)=\min\{a_i:\ 1\le i\le N,\ b_i>f\},
\]
with $a^+(f)=\infty$ if the set is empty. The effect at $z_k$ is beneficial if and only if $C_k\ge a^+(f_k)$.
\end{proposition}

The sign is thus settled by a single comparison with the past. It is positive when some earlier date had a control group no worse off than today and a treated group worse off than today. In Louisiana, that date is 2015.

\section{What can be learned at a contact}\label{sec:contact}
Suppose that $C_k$ equals a historical rank $a$ with $0<a<1$, and let $b$ be its treated probability. Let $b_-$ be the largest treated probability among historical ranks strictly below $a$, and $b_+$ the smallest among ranks strictly above $a$, anchors included. Then $b_-\le b\le b_+$, and Theorem~\ref{thm:sharp} gives
\[
I_k=
\begin{cases}
[b_--f_k,\ b-f_k] & \text{for } C_k \text{ just below } a,\\
\{b-f_k\} & \text{for } C_k=a,\\
[b-f_k,\ b_+-f_k] & \text{for } C_k \text{ just above } a.
\end{cases}
\]

\begin{definition}
The population is at an \emph{identification contact} at $z_k$ if $C_k=a$ and $b_-<b_+$. The \emph{jump} is $J=\max(b-b_-,\,b_+-b)$. Whenever $C_k$ equals a historical rank, call $\mathcal H_k=[b_--f_k,\ b_+-f_k]$ the \emph{local hull}. At a contact it is strictly longer than $I_k$.
\end{definition}

Additional pre-treatment periods can raise $b_-$ or lower $b_+$ and thereby shrink the jump, but they remove it only when $b_-=b=b_+$. The jump is a property of the population, not of a sample. Data of any finite size cannot tell the two sides of a contact apart, and the next theorem makes this precise.

Let $P_0$ be a population at a contact, and suppose that the data include $n$ independent draws from $F_{10}$ that are independent of the remaining data. We compare $P_0$ with two nearby populations. $P_n^-$ moves probability $1/n$ from $z_k$ to $z_{k+1}$, and $P_n^+$ moves it from $z_{k+1}$ to $z_k$. All other observed distributions stay fixed. For large $n$, both populations satisfy Assumptions~\ref{ass:support} and~\ref{ass:stability}, and they place $C_k$ just below and just above $a$. For intervals $A=[l,u]$ and $A'=[l',u']$, let $d_H(A,A')=\max(|l-l'|,|u-u'|)$ denote the Hausdorff distance and $\diam(A)=u-l$ the length of $A$. We write $\Prb_P$ and $\E_P$ for probability and expectation under population $P$, and $I_k(P)$ for the corresponding sharp interval.

\begin{theorem}[Limits at a contact]\label{thm:contact}
Let Assumptions~\ref{ass:support} and~\ref{ass:stability} hold at $P_0$, let $P_0$ be at an identification contact at $z_k$, and let $\mathcal P_n=\{P_0,P_n^-,P_n^+\}$. Let $0<\alpha<\tfrac12$.
\begin{enumerate}[label=(\alph*),leftmargin=*]
\item For every interval estimator $\widehat I_n$ and every $0<\tau<J/2$,
\[
\liminf_{n\to\infty}\ \max_{P\in\mathcal P_n}\Prb_P\{d_H(\widehat I_n,I_k(P))>\tau\}\ \ge\ \tfrac12 .
\]
\item If $\liminf_n\min_{P\in\mathcal P_n}\Prb_P\{I_k(P)\subseteq\widehat I_n\}\ge1-\alpha$, then for every $\delta>0$,
\[
\liminf_{n\to\infty}\ \Prb_{P_0}\{\diam(\widehat I_n)\ge b_+-b_--\delta\}\ \ge\ 1-2\alpha .
\]
\item Let $D_n\in[0,1]$ be the probability, given the data, with which a rule declares the effect beneficial. If $\limsup_n\E_{P_n^-}D_n\le\alpha$, then $\limsup_n\E_{P_0}D_n\le\alpha$. If $b_-\le f_k$, the effect is not beneficial under $P_n^-$, so this applies to every rule whose asymptotic level $\alpha$ holds uniformly over populations at which the effect is not beneficial.
\end{enumerate}
\end{theorem}

Part (a) implies that no estimator of the identified range can be uniformly consistent over a neighborhood of a contact. Part (b) shows that valid confidence intervals must be wide near a contact, even at $P_0$, where the identified set is a single point. Part (c) concerns the sign. When $b_-\le f_k<b$, the effect is beneficial at $P_0$ but not at $P_n^-$, so a rule that rarely makes a false claim at $P_n^-$ also rarely detects the benefit at $P_0$. In Louisiana in 2018, the only historical point below the contact is the anchor at zero; hence $b_-=0$ and part (c) applies.

In words, $b_-\le f_k$ says that no earlier date at which the control group was better off than today shows the treated group worse off than today. This condition cannot be dropped. When $b_->f_k$, the benefit can be detected with probability approaching one (Theorem~\ref{thm:learn}), even though parts (a) and (b) continue to hold.

\section{Inference}\label{sec:inference}
\subsection{Exact projection with uncertain ranks}
Let $\eta$ collect $(a_i,b_i)_{1\le i\le N}$ and $(C_k,f_k)_{k<K}$, and suppose that we have a confidence rectangle $R$ for $\eta$, with bands $[a_i^-,a_i^+]$, $[b_i^-,b_i^+]$, $[C_k^-,C_k^+]$ and $[f_k^-,f_k^+]$ in $[0,1]$. Distribution functions are nondecreasing in the threshold. We can therefore raise each lower limit to the largest lower limit at smaller thresholds of the same date, and lower each upper limit to the smallest upper limit at larger thresholds. This removes no distribution function from the rectangle. We refer to the result as the \emph{tightened} bands, and all limits below are tightened ones. The anchors have degenerate bands. The control supports are taken as known, which is automatic for a binary outcome.

Since stability may hold only approximately, we introduce an allowance $\varepsilon\ge0$ for lack of fit in the history. In the \emph{ordinal model with allowance} $\varepsilon$, historical ranks $x_i$ and treated probabilities $y_i$ lie in their bands and are nondecreasing within each date. There is a nondecreasing function $g:[0,1]\to[0,1]$ with $g(0)=0$, $g(1)=1$ and $|y_i-g(x_i)|\le\varepsilon$ for $1\le i\le N$. The current ranks $C_1\le\cdots\le C_{K-1}$ and probabilities $f_1\le\cdots\le f_{K-1}$ also lie in their bands, and the counterfactual probability at rank $C_k$ is $g(C_k)$. With $\varepsilon=0$ and known probabilities, this reduces to the model of Theorem~\ref{thm:sharp}. For $1\le i\le N$, let
\[
\ell_i=\max(0,\,b_i^--\varepsilon),\qquad v_i=\min(1,\,b_i^++\varepsilon),
\]
and for the anchors let $\ell_0=v_0=0$ and $\ell_{N+1}=v_{N+1}=1$. These are the bounds that the model places on $g(x_i)$.

\begin{theorem}[Exact projection]\label{thm:proj}
Suppose that all tightened bands are nonempty.
\begin{enumerate}[label=(\alph*),leftmargin=*]
\item The rectangle contains a point of the ordinal model if and only if $a_i^-<a_j^+$ for every pair $(i,j)$, $0\le i,j\le N+1$, with $v_i<\ell_j$.
\item If so, and if $C_k^-<C_{k+1}^+$ for $k<K-1$, the set of attainable vectors $(g(C_1),\ldots,g(C_{K-1}))$ is
\[
\{(w_1,\ldots,w_{K-1}):\ \low_k\le w_k\le\upp_k\ \text{for all }k,\ \ w_1\le\cdots\le w_{K-1}\},
\]
where $i$ ranges over $0,\ldots,N+1$ and
\begin{equation}\label{eq:endpoints}
\low_k=\max_{i:\,a_i^+\le C_k^-}\ell_i,\qquad \upp_k=\min_{i:\,a_i^-\ge C_k^+}v_i .
\end{equation}
\item If the rectangle contains a point of the model, the exact range of the reduction $g(C_k)-f_k$ is $\widehat I_k(\varepsilon)=[\low_k-f_k^+,\ \upp_k-f_k^-]$.
\end{enumerate}
\end{theorem}

Equation \eqref{eq:endpoints} evaluates the bound of Theorem~\ref{thm:sharp} at the least favorable corner of the rectangle, separately for each end. The lower end, for instance, uses only historical ranks that are certainly at or below the current one. Because the bands are tightened first, pairwise comparisons suffice; longer chains of comparisons neither change whether the model fits nor tighten \eqref{eq:endpoints}. The computation needs at most $(N+2)^2+2(N+2)$ comparisons for each $k$, whatever the sample size.

\begin{corollary}[Allowances]\label{cor:allow}
Let the conditions of Theorem~\ref{thm:proj} hold and let $C_k^-<1$. Define
\[
\varepsilon_{\min}=\max\Bigl\{0,\ \max_{(i,j):\,a_j^+\le a_i^-}\tfrac12(b_j^--b_i^+),\ \max_{j:\,a_j^+=0}b_j^-,\ \max_{i:\,a_i^-=1}(1-b_i^+)\Bigr\},
\]
where $1\le i,j\le N$ and empty maxima are omitted. Let $B_k=\max\{b_i^-:\,1\le i\le N,\ a_i^+\le C_k^-\}$, or $0$ if there is no such $i$. The rectangle contains a point of the ordinal model if and only if $\varepsilon\ge\varepsilon_{\min}$. The lower end of $\widehat I_k(\varepsilon)$ is then positive if and only if $\varepsilon<B_k-f_k^+$.
\end{corollary}

In applications we report $\varepsilon_{\min}$, which measures how far the history is from stability, and $B_k-f_k^+$, the supremum of the allowances that keep the sign. Neither requires choosing an allowance in advance, and if the second does not exceed the first, no allowance delivers a sign. Their ratio says how many times larger than the worst departure in the history a departure after treatment must be to overturn the sign. It plays the role of the relative-magnitude bound of \citet{RambachanRoth2023}, for stability rather than for parallel trends.

\subsection{Coverage and width}
We report $\widehat I_k=[\low_k-f_k^+,\ \upp_k-f_k^-]$ with $\varepsilon=0$ when all tightened bands are nonempty and the condition in Theorem~\ref{thm:proj}(a) holds, and $\widehat I_k=[-1,1]$ otherwise.

\begin{proposition}[Validity and width]\label{prop:width}
Let Assumptions~\ref{ass:support} and~\ref{ass:stability} hold.
\begin{enumerate}[label=(\alph*),leftmargin=*]
\item For every sample size, $\Prb\{I_k\subseteq\widehat I_k\text{ for all }k<K\}\ge\Prb\{\eta\in R\}$.
\item Fix a population and $k<K$. Suppose that $\liminf_n\Prb(\eta\in R)\ge1-\alpha$ and that the largest tightened band width, $\omega_n$, converges to zero in probability. Let $\mathcal H_k$ be the local hull if $C_k$ equals a historical rank, and $\mathcal H_k=I_k$ otherwise. For every $\delta>0$, with limiting probability at least $1-\alpha$, $\widehat I_k$ lies within $\delta$ of $\mathcal H_k$:
\[
\liminf_{n\to\infty}\Prb\{\widehat I_k\subseteq[\min\mathcal H_k-\delta,\ \max\mathcal H_k+\delta]\}\ge1-\alpha .
\]
\end{enumerate}
\end{proposition}

Because coverage is inherited from the rectangle, it is uniform over any class of populations for which the rectangle is uniformly valid, near contacts as well as away from them. If the rectangle is uniformly valid near a contact, Theorem~\ref{thm:contact}(b) applies to $\widehat I_k$. No valid interval can then be shorter than the local hull by a fixed amount, and part (b) shows that the projected interval is longer by at most $2\delta$. Away from contacts, with limiting probability at least $1-\alpha$, the interval lies within any $\delta$ of the sharp interval. Both statements hold at a fixed population, and the researcher does not need to know which case applies.

The rectangle need not come from Bonferroni bands. When the estimates are jointly normal, a common critical value for the largest standardized deviation gives a valid rectangle that is no larger. With independent samples this is the \v{S}id\'ak correction. No choice of rectangle removes the width imposed by Theorem~\ref{thm:contact}(b).

Part (b) also leads to a characterization of when the sign can be learned at a contact.

\begin{theorem}[Learning the sign]\label{thm:learn}
Let $P_0$ be at an identification contact at $z_k$.
\begin{enumerate}[label=(\alph*),leftmargin=*]
\item If $b_-\le f_k$, every rule with asymptotic level $\alpha$ along $P_n^-$ declares a benefit at $P_0$ with limiting probability at most $\alpha$ (Theorem~\ref{thm:contact}(c)).
\item Let $b_->f_k$ and let Assumptions~\ref{ass:support} and~\ref{ass:stability} hold. Suppose that $\Prb(\eta\in R)\ge1-\alpha_n-r_n$ at every population, where $\alpha_n\to0$ and $r_n\to0$ do not depend on the population, and that $\omega_n\to0$ in probability at $P_0$. Then $\Prb_{P_0}\{\min\widehat I_k>0\}\to1$. At every population where the effect at $z_k$ is not beneficial, $\Prb\{\min\widehat I_k>0\}\le\alpha_n+r_n$.
\end{enumerate}
\end{theorem}

Hence the sign can be learned at a contact if and only if $b_->f_k$, that is, if the history shows a benefit just below the contact.

\subsection{A direct test for the sign}
The projected interval is informative about both the size and the sign of the effect. When only the sign matters, a more powerful procedure is available. By Proposition~\ref{prop:sign}, the effect is not beneficial if and only if every historical pair $i=1,\ldots,N$ violates at least one of the inequalities
\[
C_k\ge a_i,\qquad b_i>f_k .
\]
Let $p_i^R$ be a valid one-sided $p$-value for the null hypothesis $C_k\le a_i$, and let $p_i^B$ be one for $b_i\le f_k$. Lemma~D.1 in Appendix~D gives conditions under which normal-based $p$-values of this kind are valid with independent clusters. Let $\mathcal M\subseteq\{1,\ldots,N\}$ be a nonempty set of $M$ pairs chosen before looking at the data, and define
\begin{equation}\label{eq:pvalue}
p_k=\min\Bigl\{1,\ M\min_{i\in\mathcal M}\max(p_i^R,p_i^B)\Bigr\}.
\end{equation}

\begin{proposition}[Sign test]\label{prop:test}
Let Assumptions~\ref{ass:support} and~\ref{ass:stability} hold and let $k<K$. If each $p_i^R$ and $p_i^B$ is valid under its own null hypothesis, then $\Prb(p_k\le\alpha)\le\alpha$ whenever the effect at $z_k$ is not beneficial. If the $p$-values are asymptotically valid uniformly over a class of populations, so is $p_k$. If, in addition, each $p$-value is consistent against fixed alternatives, then $\Prb(p_k\le\alpha)\to1$ whenever some $i\in\mathcal M$ has $a_i<C_k$ and $b_i>f_k$.
\end{proposition}

For each pair, the test rejects only when both $p$-values are small, which makes it an intersection--union test \citep{BergerHsu1996}. The factor $M$ accounts for the search over pairs, and no assumption is needed on the dependence among the estimates. All pairs share the estimate of $C_k$, so a \v{S}id\'ak correction is not justified. With $M\le9$ in our application, the factor $M$ costs little.

The test and the projected interval rely on the same comparisons. If $C_k^-<1$ and the model fits, \eqref{eq:endpoints} shows that the projected lower end is positive exactly when some pair satisfies $a_i^+\le C_k^-$ and $b_i^->f_k^+$. Projection therefore needs two confidence bands to be disjoint. The test instead uses the standard error of the difference, which is smaller than the sum of the two standard errors, and it splits $\alpha$ over fewer statements. The test, however, carries no information about the size of the effect.

When the history and $f_k$ are known, one can take $M=1$ and use the pair at $a^+(f_k)$. The null hypothesis is then $C_k<a^+(f_k)$, and the test reduces to a one-sided test on a binomial probability. It is equivalent to asking whether an exact one-sided lower confidence limit for $C_k$ is at least $a^+(f_k)$, so it coincides with one-sided projection and is most powerful up to discreteness.

\section{Finite-sample comparisons}\label{sec:finite}
\paragraph{Known history.}
We start by isolating uncertainty about the current rank. The historical pairs $(.2,b_-)$, $(.4,.3)$ and $(.7,.7)$ and the treated probability $f=.2$ are known, and the current rank $C$ is estimated from $n=1600$ independent binary observations. The contact is at $.4$. Just below the contact the effect is not beneficial when $b_-=.1$, but it is when $b_-=.25$. The plug-in interval evaluates $I_k$ at the estimated rank. The percentile bootstrap resamples the rank and takes percentiles of the two endpoints.

Table~\ref{tab:finite} sets $C=.4-1/n$, just below the contact, and its entries are exact binomial probabilities rather than simulation frequencies. Whatever the value of $b_-$, the plug-in interval covers the sharp interval only about half of the time. When $b_-=.1$, it also declares a nonexistent benefit in 49 percent of samples. When $b_-=.25$, the sign it reports is always correct, even though the interval itself is wrong half of the time. The projected interval covers with probability .978. The percentile bootstrap does equally well in this design, because the endpoints are monotone in the estimated rank, but it comes with no exact guarantee.

\begin{table}[!htbp]\centering\small
\caption{Coverage and declared benefits just below a contact}\label{tab:finite}
\begin{tabular}{lcccc}\toprule
 &\multicolumn{2}{c}{No benefit below ($b_-=.1$)}&\multicolumn{2}{c}{Benefit below ($b_-=.25$)}\\
\cmidrule(lr){2-3}\cmidrule(lr){4-5}
 & Coverage & Benefit declared & Coverage & Benefit declared\\\midrule
Plug-in interval & .511 & .489 & .511 & 1.000\\
Percentile bootstrap & .978 & .022 & .978 & 1.000\\
Projected interval & .978 & .022 & .978 & 1.000\\
Sign test & -- & .044 & -- & 1.000\\\bottomrule
\end{tabular}
\par\smallskip\parbox{.92\linewidth}{\footnotesize\textit{Notes:} $n=1600$ and $C=.4-1/n$. Nominal coverage is 95 percent and the nominal level of the sign test is 5 percent. The sign test uses the single pair at $a^+(f)$. Exact probabilities, rounded.}
\end{table}

Above the contact, the sign test is more powerful than projection. When $C$ exceeds $.4$ by two standard errors and $b_-=.1$, the sign test declares a benefit with probability .632, compared with .513 for the two-sided projected interval.

\paragraph{Estimated history.}
We next let all probabilities be estimated. There are two historical pairs, $(a_1,b_1)$ and $(a_2,b_2)$, and six independent binomial samples of size $n=800$. We compare three exact procedures. The projected interval uses two-sided Clopper--Pearson bands. One-sided projection uses only the limits that bear on the lower end of the interval, at the same level. The sign test uses Fisher's exact $p$-values. By construction, each declares a nonexistent benefit with probability at most 5 percent. Table~\ref{tab:unknown} reports how often each procedure declares a benefit.

\begin{table}[!htbp]\centering\small
\caption{Declared benefits when the history is estimated}\label{tab:unknown}
\begin{tabular}{lccc}\toprule
 & Projected & One-sided & Sign\\
Design & interval & projection & test\\\midrule
\multicolumn{4}{l}{\textit{Effect not beneficial}}\\
Rank just below contact & .000 & .000 & .019\\
No benefit at the second pair & .000 & .000 & .020\\
One of each & .000 & .001 & .041\\[2pt]
\multicolumn{4}{l}{\textit{Effect beneficial}}\\
Rank above contact & .041 & .088 & .553\\
Benefit just below contact & .078 & .144 & .650\\
Small benefit at the second pair & .106 & .184 & .700\\\bottomrule
\end{tabular}
\par\smallskip\parbox{.92\linewidth}{\footnotesize\textit{Notes:} Six binomial samples of size $800$; 40,000 replications; standard errors at most .0025. Appendix~E gives the parameter values and further designs. Coverage of the projected interval is at least .995 in every design.}
\end{table}

Testing the sign directly brings a large gain in power, because the projected interval accounts for twelve confidence limits and needs bands to separate.

\section{Late Medicaid expansions}\label{sec:app}
\subsection{Design}
The Affordable Care Act allowed states to extend Medicaid to low-income adults from January 2014, and studies of this first wave find large gains in coverage \citep{Courtemanche2017}. Later expansions suit our purpose: several pre-expansion years are available, and in many states uninsured rates had stopped falling, or even risen, before 2019.

The sample contains every state that expanded after January 1, 2015 and no later than January 1, 2019, and that borders a state with no expansion by the end of 2019. Three states qualify: Louisiana (July 2016), Montana (January 2016) and Virginia (January 2019). We chose this rule after seeing the data and report every state that meets it. Each control group is the equally weighted average of the bordering states without an expansion. These are Texas and Mississippi for Louisiana; Idaho, Wyoming and South Dakota for Montana; and North Carolina and Tennessee for Virginia. The post-treatment year is 2019, the last year before the pandemic, and the history consists of every year from 2010 to the year before the expansion.

The outcome is an indicator for being insured, so that $F_{td}(0)$ is the uninsured rate. We estimate the rates for the civilian noninstitutionalized population from the public-use microdata of the American Community Survey \citep{CensusPUMS}, with the person weights. Standard errors come from the survey's 80 replicate weights. The survey draws a new sample every year and samples each state separately, so we treat estimates for different state-years as independent (Appendix~F). Figure~\ref{fig:la} and the opening example use the rounded published rates \citep{Census2013,Census2016,Census2018,Census2019}.

\subsection{Results}
Table~\ref{tab:late} summarizes the results. At the point estimates, the Louisiana and Virginia histories satisfy condition \eqref{eq:compat} up to allowances of 0.08 and 0.07 points, well below their standard errors.

\begin{table}[!htbp]\centering\small
\caption{Reductions in the uninsured rate in 2019 (percentage points)}\label{tab:late}
\begin{tabular}{lccc}\toprule
 & Louisiana & Montana & Virginia\\\midrule
Pre-expansion years used & 6 & 6 & 9\\
Control rate, 2019 & 15.64 & 10.72 & 10.75\\
Actual rate, 2019 & 8.89 & 8.27 & 8.01\\[2pt]
Smallest allowance that fits & .08 & .95 & .07\\
Sharp interval at that allowance & $[3.1,\,5.7]$ & $[-8.3,\,4.2]$ & $[1.2,\,2.9]$\\
Largest allowance that keeps the sign & 3.15 & none & 1.27\\
Difference-in-differences & 4.0 & 3.0 & 0.9\\[2pt]
95\% projected interval & $[-9.5,\,9.1]$ & $[-9.8,\,11.8]$ & $[-8.6,\,4.1]$\\
Relative-magnitude breakdown $\bar M$ & 8.0 & 0.8 & 0.7\\
\quad with simultaneous bands & .36 & none & none\\[2pt]
Sign test, $p$-value & .002 & 1.000 & .006\\
\quad adjusted for three states & .005 & 1.000 & .019\\\bottomrule
\end{tabular}
\par\smallskip\parbox{.94\linewidth}{\footnotesize\textit{Notes:} Estimates from the ACS public-use microdata. The control rate averages bordering states without an expansion. Allowances and sharp intervals are computed at the point estimates, and the sign is kept for allowances strictly below the limit shown. Difference-in-differences uses the last pre-expansion year as the base. Projected intervals use simultaneous bands for each state separately. The breakdown $\bar M$ is the largest value for which a level bound in the spirit of \citet{RambachanRoth2023} stays positive, with departures measured from the last pre-expansion year; ``none'' means it includes zero even at $\bar M=0$. The last row multiplies $p$-values by three.}
\end{table}

Under stability, and with the smallest allowance, the estimates imply that the expansion reduced Louisiana's uninsured rate by between 3.1 and 5.7 percentage points. The decisive comparison is with 2015. By 2019 the control average had risen 0.9 points above its 2015 level, while Louisiana's own rate had fallen 3.2 points below it. Their $z$ statistics are 3.5 and 9.6 (Appendix~F), and the sign test rejects at the 1 percent level after adjusting for the three states. At the point estimates, the sign survives departures from stability about 39 times as large as the worst one in the history; for Virginia the factor is 18.

The projected interval, by contrast, includes zero, because it requires the bands for the control average in 2015 and 2019 to be disjoint, and they overlap. With Texas alone as the control, a larger increase after 2015 and larger samples make the bands disjoint, and the projected interval becomes $[1.8,\,9.1]$. With Mississippi alone, the 0.3 point increase between 2015 and 2019 is within sampling error, and neither procedure supports a sign.

In the spirit of \citet{RambachanRoth2023}, we bound the post-treatment departure from parallel trends in levels by $\bar M$ times the largest pre-treatment departure, both measured from the last pre-expansion year. For Louisiana, with departures measured from 2015, the reduction stays positive for $\bar M<8.0$ at the point estimates, but only for $\bar M<.36$ with the simultaneous bands of the projected interval. This level analysis needs nearly parallel trends, while the sign test makes no assumption about the scale.

Virginia's 2019 control average is only 0.01 points above its 2015 value, so the comparisons that carry its sign test are with 2016 and 2017. In those years the control rates were lower than in 2019 and Virginia's rate was higher. In Montana the 2019 control rate lies below every pre-expansion value, so no earlier year offers a favorable comparison. Restricting the sample to people under 65, the main target of the expansions, gives adjusted $p$-values below .001 for Louisiana and of .09 for Virginia.

Virginia also illustrates how the base year and the scale can change the sign of a difference-in-differences estimate. In levels, the base years 2010, 2011 and 2012 give increases in the uninsured rate of 0.5 to 0.7 points, whereas in log odds all three give reductions of about 0.5 points. The sign test for this comparison gives $p=.010$ before adjustment.

\subsection{The contact in 2018}
In the published tables, the 2018 control average equals its 2015 value, and the plug-in interval collapses to the single value 3.9. The microdata put the 2018 average 0.17 points higher, with a standard error of 0.22 for the difference, so the data cannot tell on which side of the contact 2018 lies. The plug-in interval at the smallest allowance, $[4.0,\,6.6]$, looks informative. The local hull of the contact at the 2015 rank runs from $-7.9$ to $6.6$, and Theorem~\ref{thm:contact}(b) suggests that any valid interval must be about that wide. The projected interval is $[-8.5,\,8.0]$.

To see how the procedures behave around this contact, we draw normal estimates centered at the Louisiana history and vary the 2019 control rate. At a control rate of 14.77, just below the contact, the effect is not beneficial. The plug-in interval still declares a benefit in 48 percent of samples, and the sign test in under 1 percent. At the estimated rate of 15.64, the sign test detects the benefit in 86 percent of samples and one-sided projection in 38 percent (Appendix~F).

\subsection{How credible is stability?}
We check for false positives by treating each year from 2013 onward as if it were the post-treatment year, with only earlier years as the history. None of these placebo comparisons is significant by the sign test. At the point estimates, two placebo intervals exclude zero: Virginia in 2018 at $[0.1,\,0.6]$, with unadjusted $p=.29$, and Louisiana in 2013 at $[-16.8,\,-0.2]$. Both rest on differences of less than 0.2 points, well within sampling error. Montana's placebos need an allowance of 0.95 points, two of Louisiana's need 0.08 and Virginia's need 0.01. Most placebo intervals are wide because control rates were falling.

Stability after the expansion cannot be tested. The main threat in Louisiana is a shock after 2015 that raised uninsured rates in Texas or Mississippi but would not have affected Louisiana. The sign requires a control average of at least 14.78, against an estimated 15.64. Holding Texas at its 2015 rate gives a control average of 14.94, and holding Mississippi at its 2015 rate gives 15.48. Neither state's increase alone carries the sign. The sign is lost only if state-specific shocks added more than 0.86 points to the control average, or if Louisiana's untreated rate departs from the historical relationship by at least 3.15 points.

Appendices~F and~G report three designs in which the pre-treatment data do not identify the sign, namely Kentucky's expansion in 2014, a minimum-wage increase and a job-training experiment.

\section{Conclusion}
With discrete outcomes, the range of effects consistent with the history can jump when a current probability crosses a past one. Near such a point the range cannot be estimated reliably and valid intervals are wide. The sign of the effect can still be learned when some earlier period shows the treated group doing worse than now while the control group was doing no worse. Applied work that reports bounds for discrete outcomes should check how close current probabilities are to their past values.

\clearpage
\appendix
\numberwithin{lemma}{section}\numberwithin{table}{section}\numberwithin{equation}{section}
\renewcommand{\thelemma}{\Alph{section}.\arabic{lemma}}\renewcommand{\thetable}{\Alph{section}.\arabic{table}}\renewcommand{\theequation}{\Alph{section}.\arabic{equation}}
\section{Limits under indistinguishability}\label{app:limits}
This section proves Theorem~2, starting from a version of the argument that applies to general models. Let $P$ index populations, let $Q_{n,P}$ be the distribution of the data under $P$, and let $I(P)=[l(P),u(P)]$ be a scalar identified interval. We write $\|Q-Q'\|_{TV}=\sup_E|Q(E)-Q'(E)|$ for the total variation distance.

\begin{lemma}\label{lem:limits}
Fix $P_0$ and sequences $P_{n,1},\ldots,P_{n,m}$, one of which may equal $P_0$ for all $n$. Suppose that, for each $j$, $\|Q_{n,P_{n,j}}-Q_{n,P_0}\|_{TV}\to0$ and $I(P_{n,j})\to I_j=[l_j,u_j]$ in Hausdorff distance. Let $\Delta=\max_{i,j}d_H(I_i,I_j)$, $\underline l=\min_jl_j$ and $\overline u=\max_ju_j$.
\begin{enumerate}[label=(\alph*),leftmargin=*]
\item For every interval estimator $\widehat I_n$ and $0<\tau<\Delta/2$, $\liminf_n\max_j\Prb_{P_{n,j}}\{d_H(\widehat I_n,I(P_{n,j}))>\tau\}\ge\tfrac12$.
\item Let $0<\alpha<\tfrac12$. If $\liminf_n\Prb_{P_{n,j}}\{I(P_{n,j})\subseteq\widehat I_n\}\ge1-\alpha$ for each $j$, then for every $\delta>0$, $\liminf_n\Prb_{P_0}\{\diam(\widehat I_n)\ge\overline u-\underline l-\delta\}\ge1-2\alpha$.
\item Let $D_n\in[0,1]$ be a function of the data. If $\limsup_n\E_{P_{n,j}}D_n\le\alpha$ for some $j$, then $\limsup_n\E_{P_0}D_n\le\alpha$.
\end{enumerate}
\end{lemma}

\begin{proof}
(a) Choose $i,j$ with $d_H(I_i,I_j)=\Delta$. Let $E_i=\{d_H(\widehat I_n,I(P_{n,i}))\le\tau\}$ and define $E_j$ in the same way. On $E_i\cap E_j$ the triangle inequality gives $d_H(I(P_{n,i}),I(P_{n,j}))\le2\tau$, whereas the left side converges to $\Delta>2\tau$. Hence $E_i$ and $E_j$ are disjoint for large $n$, so that $\Prb_{P_0}(E_i)+\Prb_{P_0}(E_j)\le1$, and convergence in total variation yields $\Prb_{P_{n,i}}(E_i)+\Prb_{P_{n,j}}(E_j)\le1+o(1)$. At least one of the two success probabilities is therefore at most $\tfrac12+o(1)$.

(b) Choose $i$ with $l_i=\underline l$ and $j$ with $u_j=\overline u$. By convergence in total variation, $\Prb_{P_0}\{I(P_{n,i})\subseteq\widehat I_n\}\ge1-\alpha-o(1)$, and the same holds for $j$, so both events occur with probability at least $1-2\alpha-o(1)$. On their intersection, $\widehat I_n$ contains $l(P_{n,i})$ and $u(P_{n,j})$, so its width is at least $u(P_{n,j})-l(P_{n,i})\to\overline u-\underline l$.

(c) Since $0\le D_n\le1$, $|\E_{P_0}D_n-\E_{P_{n,j}}D_n|\le\|Q_{n,P_0}-Q_{n,P_{n,j}}\|_{TV}\to0$.
\end{proof}

\paragraph{Proof of Theorem 2.}
Let $\pi_k$ and $\pi_{k+1}$ be the control probabilities of $z_k$ and $z_{k+1}$ at $t=1$. Both are positive by Assumption~1. Under $P_n^-$ they become $\pi_k-1/n$ and $\pi_{k+1}+1/n$, and under $P_n^+$ the signs are reversed, so all probabilities remain positive for large $n$. Only $C_k$ changes, to $a-1/n$ or $a+1/n$, while the other ranks and the order $C_1<\cdots<C_K$ are preserved. Since the historical pairs are unchanged, condition (1) still holds, and Theorem~1 provides a counterfactual distribution consistent with Assumptions~1 and~2. Hence $P_n^-$ and $P_n^+$ are admissible.

\emph{Distance.} For one draw from $F_{10}$, the chi-squared divergence of the perturbed distribution from the original is $n^{-2}(1/\pi_k+1/\pi_{k+1})$. Since likelihood ratios of independent draws multiply and each has mean one, the divergence for $n$ draws is
\[
\Bigl\{1+n^{-2}\Bigl(\frac1{\pi_k}+\frac1{\pi_{k+1}}\Bigr)\Bigr\}^n-1\ \longrightarrow\ 0 .
\]
The remaining data are independent of these draws and have the same distribution under all three populations, so they do not affect the divergence. By the Cauchy--Schwarz inequality, the total variation distance is at most half the square root of the divergence.

\emph{Limits.} Finitely many ranks are distinct, so for large $n$ no historical rank lies strictly between $a-1/n$ and $a$, or between $a$ and $a+1/n$. Then $I_k(P_n^-)=[b_--f_k,b-f_k]$, $I_k(P_0)=\{b-f_k\}$ and $I_k(P_n^+)=[b-f_k,b_+-f_k]$. The largest pairwise Hausdorff distance, between $I_k(P_n^-)$ and $I_k(P_n^+)$, equals $J$; the smallest lower end is $b_--f_k$ and the largest upper end is $b_+-f_k$. Parts (a) and (b) therefore follow from Lemma~A.1(a) and (b), and part (c) follows from Lemma~A.1(c) applied to the sequence $P_n^-$. When $b_-\le f_k$, the effect is not beneficial under $P_n^-$. \qed

\section{Bounds and the boundary for the sign}\label{app:bounds}
\paragraph{Proof of Theorem 1.}
\emph{Necessity.} Let $(x,y)$ be the control and untreated treated probabilities at some date and threshold, and let $u=qx+(1-q)y$. Assumption~2 requires $c(u)=qx$, hence $u-c(u)=(1-q)y$. Take two such pairs with images $u$ and $u'$. If $x<x'$, then $c(u)<c(u')$, so $u<u'$, and monotonicity of $u-c(u)$ gives $y\le y'$. If $x=x'$, then $c(u)=c(u')$, and strict monotonicity of $c$ gives $u=u'$ and hence $y=y'$. Applied to the historical pairs and the anchors, this argument yields (1); applied to $(C_k,F^{cf}(z_k))$ and every historical pair, it yields $L(C_k)\le F^{cf}(z_k)\le U(C_k)$. Since a distribution function is nondecreasing, the counterfactual vector lies in (2).

\emph{Sufficiency.} Take any finite collection of pairs that includes the anchors and satisfies the two implications in (1). After merging pairs with equal $x$, whose $y$ values coincide, we order the remaining pairs by $x$; their images $u=qx+(1-q)y$ are then strictly increasing, from 0 to 1. Let $c$ interpolate linearly between the points $(u,qx)$. On a segment between consecutive pairs $(x,y)$ and $(x',y')$ its slope is
\[
\frac{q(x'-x)}{q(x'-x)+(1-q)(y'-y)}\in(0,1].
\]
Hence $c$ is strictly increasing, $u-c(u)$ is nondecreasing, $c(0)=0$ and $c(1)=q$. At each date, $c\{H_t(z)\}=qF_{t0}(z)$ holds at every control support point. Because the untreated outcome of group 1 takes values in the control support, all distribution functions are constant between support points, and the equation holds at every $z$.

The function $c$ also corresponds to a copula for group membership and the untreated outcome. Set $\mathcal C(u,v)=(v/q)c(u)$ for $0\le v\le q$ and $\mathcal C(u,v)=c(u)+\frac{v-q}{1-q}\{u-c(u)\}$ for $q\le v\le1$. Its margins are uniform. A rectangle contained in either range of $v$ has nonnegative mass because $c$ and $u-c(u)$ are nondecreasing, and a rectangle that crosses $v=q$ is the union of two such rectangles. Since no restriction is placed on joint distributions across dates, these can be completed by independence given group membership, and the observed treated distribution $F_{11}$ is unrestricted.

With only historical pairs, this construction shows that (1) is sufficient for consistency with Assumption~2. Now let $(s_1,\ldots,s_{K-1})$ belong to (2), and set $s_K=1$. We add the pairs $(C_k,s_k)$ to the history. Two added pairs satisfy the implications because $C_1<\cdots<C_K$ and $s_1\le\cdots\le s_K$. An added pair and a historical pair satisfy them because $L(C_k)\le s_k\le U(C_k)$: if $a_i<C_k$ then $b_i\le L(C_k)\le s_k$; if $a_i>C_k$ then $b_i\ge U(C_k)\ge s_k$; and if $a_i=C_k$ then $L(C_k)\ge b_i\ge U(C_k)$, so $s_k=b_i$. The construction therefore applies, and the differences $s_k-s_{k-1}$, with $s_0=0$, are nonnegative and sum to one, so that they define a distribution on the control support.

\emph{Scalar interval.} Under (1), $L(x)\le U(x)$ for every $x$, and both functions are nondecreasing, so the vectors $(L(C_k))_k$ and $(U(C_k))_k$ belong to (2). Since (2) is convex, $s_k$ takes every value in $[L(C_k),U(C_k)]$. \qed

\paragraph{Proof of Proposition 1.}
The lower end of $I_k$ is positive if and only if some pair with $a_i\le C_k$ has $b_i>f_k$. The anchor at zero has $b_0=0\le f_k$ and the anchor at one has rank $1>C_k$, so such a pair must satisfy $1\le i\le N$. If it exists, then $C_k\ge a_i\ge a^+(f_k)$. Conversely, if $C_k\ge a^+(f_k)$, the pair attaining the minimum satisfies both conditions. \qed

\section{Exact projection}\label{app:projection}
\paragraph{Proof of Theorem 3.}
Call the restriction that ranks and treated probabilities are nondecreasing in the threshold the \emph{within-date order}. A monotone vector in the original bands lies in the tightened bands, which are subsets of the original ones, so tightening loses nothing. After tightening, $a_i^-$, $a_i^+$, $b_i^-$ and $b_i^+$ are nondecreasing in the threshold within each date, and so are $\ell_i$ and $v_i$; moreover $\ell_i\le v_i$ for all $i$. These facts are used repeatedly below.

\emph{Part (a), necessity.} Suppose that the model has a solution and $v_i<\ell_j$. Then $g(x_i)\le v_i<\ell_j\le g(x_j)$, and since $g$ is nondecreasing, $x_i<x_j$. Hence $a_i^-\le x_i<x_j\le a_j^+$.

\emph{Part (a), sufficiency.} Write $i\prec j$ if $v_i<\ell_j$. Suppose that $a_i^-<a_j^+$ whenever $i\prec j$. For each $i$ let
\[
m_i=\max\bigl(\{a_i^-\}\cup\{a_h^-:\,h\prec i\}\bigr),\qquad x_i=\min(a_i^+,\ m_i+\xi\ell_i),
\]
where $\xi>0$ is smaller than every positive difference $a_j^+-a_i^-$ over all pairs $(i,j)$. We verify four properties.

(i) \emph{Bands and anchors.} Since $m_i\ge a_i^-$ and $a_i^+\ge a_i^-$, we have $a_i^-\le x_i\le a_i^+$. In particular $x_0=0$ and $x_{N+1}=1$.

(ii) \emph{Within-date order.} Let $i$ and $j$ belong to the same date, with $i$ at the smaller threshold. Then $\ell_i\le\ell_j$, so $h\prec i$ implies $h\prec j$. Together with $a_i^-\le a_j^-$, this gives $m_i\le m_j$, and since $a_i^+\le a_j^+$, it follows that $x_i\le x_j$.

(iii) \emph{Strict order.} Let $i\prec j$. Then $\ell_i\le v_i<\ell_j$. If $h\prec i$, then $v_h<\ell_i<\ell_j$, so $h\prec j$. Hence $m_i\le m_j$ and $m_i+\xi\ell_i<m_j+\xi\ell_j$. Next, $m_i=a_h^-$ for some $h$ with $h=i$ or $h\prec i$; in both cases $h\prec j$, so $m_i<a_j^+$ by assumption. Since $\ell_i<\ell_j\le1$, the choice of $\xi$ gives $m_i+\xi\ell_i<a_j^+$. Therefore $x_i\le m_i+\xi\ell_i<\min(a_j^+,\,m_j+\xi\ell_j)=x_j$.

(iv) \emph{The function $g$.} Let $g(x)=\max\{\ell_j:\ x_j\le x\}$ for $x\in[0,1]$. The maximum is over a nonempty set because $x_0=0$, and $g$ is nondecreasing with values in $[0,1]$ and satisfies $g(x_i)\ge\ell_i$. If $g(x_i)>v_i$, some $j$ would have $x_j\le x_i$ and $\ell_j>v_i$, that is, $i\prec j$, and property (iii) would give $x_i<x_j$, a contradiction. Hence $\ell_i\le g(x_i)\le v_i$ for all $i$, including the anchors, so $g(0)=0$ and $g(1)=1$.

Finally, for $1\le i\le N$ let $y_i$ be the point of $[b_i^-,b_i^+]$ closest to $g(x_i)$. The bounds $\ell_i\le g(x_i)\le v_i$ imply $|y_i-g(x_i)|\le\varepsilon$. Projection onto an interval is nondecreasing in the point and in both limits of the interval, and within each date $g(x_i)$, $b_i^-$ and $b_i^+$ are nondecreasing; hence so is $y_i$. Last, take $C_k=C_k^-$ and $f_k=f_k^-$ for $k<K$; the tightened lower limits lie in their bands and are nondecreasing in $k$. We have thus constructed a solution of the model.

\emph{Part (b).} Fix a vector $(w_1,\ldots,w_{K-1})\in[0,1]^{K-1}$. We ask whether the model has a solution with $g(C_k)=w_k$ for all $k$. Since the counterfactual distribution function is nondecreasing, $w_1\le\cdots\le w_{K-1}$ is necessary, and we assume it. We then treat the current thresholds as one more date, with additional indices $\kappa_1,\ldots,\kappa_{K-1}$, rank bands $[C_k^-,C_k^+]$ and degenerate limits $\ell_{\kappa_k}=v_{\kappa_k}=w_k$. The proof of part (a) uses only the monotonicity of $a^-$, $a^+$, $\ell$ and $v$ within dates, which holds for the added date, and the variables $y_i$ are needed only for historical indices. A solution therefore exists if and only if $a_i^-<a_j^+$ for every pair with $v_i<\ell_j$ in the enlarged system. We go through the pairs.

Historical pairs satisfy the condition because the model has a solution. Two added indices satisfy $v_{\kappa_k}<\ell_{\kappa_h}$ only if $w_k<w_h$, hence $k<h$, and the condition $C_k^-<C_h^+$ then follows from $C_k^-<C_{k+1}^+\le C_h^+$. For a historical $i$ and an added $\kappa_k$ there are two conditions: $w_k<\ell_i$ requires $C_k^-<a_i^+$, and $v_i<w_k$ requires $a_i^-<C_k^+$. Equivalently, $w_k\ge\ell_i$ whenever $a_i^+\le C_k^-$, and $w_k\le v_i$ whenever $a_i^-\ge C_k^+$, which are the bounds $\low_k\le w_k\le\upp_k$. The index sets in (3) are nonempty because they contain the anchors at zero and one, respectively.

\emph{Part (c).} Fix $k$ and $w\in[0,1]$. Apply the argument of part (b) with the single added index $\kappa$, rank band $[C_k^-,C_k^+]$ and limits $\ell_\kappa=v_\kappa=w$. No pair of added indices arises, so the condition on current ranks is not needed, and a solution with $g(C_k)=w$ exists if and only if $\low_k\le w\le\upp_k$. The other current ranks impose no restriction on $g$. If the rank chosen for $C_k$ is $x$, set $C_h=\min(C_h^+,x)$ for $h<k$ and $C_h=\max(C_h^-,x)$ for $h>k$; these values lie in their bands and are nondecreasing in $h$. Since the rectangle contains a point of the model, whose value of $g(C_k)$ satisfies these bounds, $\low_k\le\upp_k$. The vectors of tightened upper and lower limits for $(f_h)_h$ are nondecreasing and attain $f_k^+$ and $f_k^-$, and the $f_h$ enter no other restriction. Hence the range of $g(C_k)-f_k$ is $[\low_k-f_k^+,\upp_k-f_k^-]$. \qed

\paragraph{Remark.} The conditions checked in part (b) are necessary and sufficient, so combining restrictions along chains of indices cannot tighten (3).

\paragraph{Proof of Corollary 1.}
By Theorem~3(a) the model has no solution if and only if some pair has $v_i<\ell_j$ and $a_i^-\ge a_j^+$. For two historical indices, $v_i<\ell_j$ is equivalent to $b_i^++\varepsilon<b_j^--\varepsilon$: if $b_j^--\varepsilon\le0$, neither inequality can hold, and otherwise $\ell_j=b_j^--\varepsilon\le1$, and $\min(1,b_i^++\varepsilon)<\ell_j$ holds if and only if $b_i^++\varepsilon<\ell_j$. Hence no violation occurs among historical indices if and only if $\varepsilon\ge\frac12(b_j^--b_i^+)$ for all such pairs with $a_j^+\le a_i^-$. If $i=0$, a violation means $a_j^+=0$ and $\ell_j>0$, that is, $\varepsilon<b_j^-$. If $j=N+1$, it means $a_i^-=1$ and $v_i<1$, that is, $\varepsilon<1-b_i^+$. Pairs with $j=0$ or $i=N+1$ never satisfy $v_i<\ell_j$, and the pair $(0,N+1)$ has $a_0^-=0<1=a_{N+1}^+$, which proves the first claim.

Let $\varepsilon\ge\varepsilon_{\min}$. Since $C_k^-<1$, the anchor at one does not enter $\low_k$, and because $\ell_i=\max(0,b_i^--\varepsilon)$, we have $\low_k=\max\{0,\,B_k-\varepsilon\}$. As $f_k^+\ge0$, $\low_k>f_k^+$ if and only if $B_k-\varepsilon>f_k^+$. \qed

\paragraph{Proof of Proposition 2.}
(a) Suppose that $\eta\in R$. The true ranks and probabilities are monotone within dates, so they lie in the tightened bands, which are therefore nonempty. By Theorem~1, the population satisfies (1). For any vector in (2), the pairs in the history together with $(C_k,s_k)$ satisfy (1), and linear interpolation gives a nondecreasing $g$ with $g(a_i)=b_i$ and $g(C_k)=s_k$. This is a point of the ordinal model with $\varepsilon=0$, so the rectangle contains a point of the model and, by Theorem~3(c), $\widehat I_k$ contains $s_k-f_k$. Since $s_k$ ranges over $[L(C_k),U(C_k)]$ as the vector varies, $I_k\subseteq\widehat I_k$, simultaneously for all $k$.

(b) On the event $\eta\in R$, part (a) shows that the rectangle contains a point of the model, so $\widehat I_k$ is given by (3) with $\varepsilon=0$. Let $\omega_n$ denote the largest tightened band width. Because $\omega_n\to0$ in probability and there are finitely many distinct ranks, with probability approaching one every $i$ with $a_i<C_k$ satisfies $a_i^+\le C_k^-$ on this event. Then
\[
\low_k-f_k^+\ \ge\ \max_{i:\,a_i<C_k}b_i^--f_k^+\ \ge\ \max_{i:\,a_i<C_k}b_i-f_k-2\omega_n .
\]
These inequalities hold for the tightened bands, since tightening only raises lower limits and lowers upper limits while keeping the true values inside. The maximum on the right is $b_-$ if $C_k$ equals a historical rank and $L(C_k)$ otherwise, so in both cases the right side equals $\min\mathcal H_k-2\omega_n$. The argument for the upper end is symmetric. Hence $\widehat I_k\subseteq[\min\mathcal H_k-2\omega_n,\max\mathcal H_k+2\omega_n]$ on an event whose probability has limit inferior at least $1-\alpha$, and $2\omega_n\le\delta$ with probability approaching one. \qed

\paragraph{Proof of Theorem 4.}
(a) This is Theorem~2(c).
(b) Let the effect at $z_k$ not be beneficial at some population, so that $\min I_k\le0$. On the event $\eta\in R$, Proposition~2(a) gives $I_k\subseteq\widehat I_k$ and hence $\min\widehat I_k\le0$, so $\Prb\{\min\widehat I_k>0\}\le\Prb(\eta\notin R)\le\alpha_n+r_n$. Now consider $P_0$. The proof of Proposition~2(b) applies with $\alpha$ replaced by $\alpha_n+r_n$; the event $\eta\in R$ now has probability tending to one, and on it $\min\widehat I_k\ge\min\mathcal H_k-2\omega_n=b_--f_k-2\omega_n$ with probability approaching one. Since $b_->f_k$ and $\omega_n\to0$ in probability, $\Prb_{P_0}\{\min\widehat I_k>0\}\to1$. \qed

\section{The sign test and marginal inference}\label{app:test}
\paragraph{Proof of Proposition 3.}
Suppose that the effect at $z_k$ is not beneficial. By Proposition~1, every $i$ satisfies $C_k<a_i$ or $b_i\le f_k$, so for each $i$ at least one of the null hypotheses $C_k\le a_i$ and $b_i\le f_k$ is true. Hence
\[
\Prb\{\max(p_i^R,p_i^B)\le\alpha/M\}\le\alpha/M .
\]
If $\alpha<1$, the event $p_k\le\alpha$ requires this event for at least one of the $M$ pairs considered, and summing over the pairs gives the result. If the marginal bounds hold up to errors that vanish uniformly, so does their sum. For consistency, take $i\in\mathcal M$ with $a_i<C_k$ and $b_i>f_k$. Both of its null hypotheses are false, so $p_i^R$ and $p_i^B$ converge to zero in probability, and $p_k\le M\max(p_i^R,p_i^B)\to0$. \qed

\paragraph{Known history.}
Let the history and $f_k$ be known, let $a=a^+(f_k)\in(0,1)$, and let $X$ be binomial with parameters $n$ and $C_k$. The effect is beneficial if and only if $C_k\ge a$. The test that rejects when $\Prb_a(X\ge x)\le\alpha$ at the observed count $x$ has level $\alpha$ for $C_k\le a$, and since the binomial family has a monotone likelihood ratio, it is most powerful against every $C_k>a$ among tests of the same size. The one-sided Clopper--Pearson lower limit is the value $\gamma$ that solves $\Prb_\gamma(X\ge x)=\alpha$. Because $\Prb_\gamma(X\ge x)$ is increasing in $\gamma$, this limit is at least $a$ if and only if $\Prb_a(X\ge x)\le\alpha$, so the test and one-sided projection make the same decisions.

\paragraph{Sufficient conditions for marginal inference.}
The projection requires simultaneous bands and the test requires marginal $p$-values. Both can be built from one-sided normal limits for each probability or difference, combined through the Bonferroni inequality. The following lemma gives conditions under which such limits are valid with independent clusters that need not be identically distributed.

\begin{lemma}\label{lem:cluster}
For each $n$ let $X_{n1},\ldots,X_{nn}$ be independent random vectors of fixed dimension with $\sup_{n,g}\E\|X_{ng}\|^{2+\delta}<\infty$ for some $\delta>0$. Let $\bar X=n^{-1}\sum_gX_{ng}$ and $m_n=\E\bar X$. Let $\varphi$ be a scalar function that is continuously differentiable on a neighborhood of a compact set containing all $m_n$. Let $d_n=\nabla\varphi(m_n)$, $\hat d=\nabla\varphi(\bar X)$, and
\[
V_n=\frac1n\sum_{g=1}^n\Var(d_n'X_{ng}),\qquad \widehat V=\frac1n\sum_{g=1}^n\{\hat d'(X_{ng}-\bar X)\}^2 .
\]
If $\liminf_nV_n>0$, then for every $z>0$,
\[
\limsup_{n\to\infty}\Prb\bigl\{\varphi(\bar X)-\varphi(m_n)>z(\widehat V/n)^{1/2}\bigr\}\le1-\Phi(z),
\]
where $\Phi$ is the standard normal distribution function. The same bound holds for $\varphi(m_n)-\varphi(\bar X)$.
\end{lemma}

\begin{proof}
The moment bound implies $\bar X-m_n=O_P(n^{-1/2})$. The gradient of $\varphi$ is uniformly continuous near the compact set, so
\[
\sqrt n\{\varphi(\bar X)-\varphi(m_n)\}=n^{-1/2}\sum_gd_n'(X_{ng}-\E X_{ng})+o_P(1).
\]
The variance of the sum is $V_n$, which is bounded and bounded away from zero, and Lyapunov's condition follows from the moment bound, so the sum divided by $V_n^{1/2}$ converges in distribution to a standard normal variable.

Let $W_n=n^{-1}\sum_g\E\{d_n'(X_{ng}-m_n)\}^2$. Expanding around $\E X_{ng}$ gives
\[
W_n=V_n+\frac1n\sum_g\{d_n'(\E X_{ng}-m_n)\}^2\ \ge\ V_n .
\]
The variables $\{d_n'(X_{ng}-m_n)\}^2$ are independent with bounded moments of order $1+\delta/2$, so their average minus $W_n$ converges to zero in probability. By the Cauchy--Schwarz inequality, replacing $m_n$ by $\bar X$ and $d_n$ by $\hat d$ changes the average by $o_P(1)$, and hence $\widehat V-W_n\to0$ in probability. Along any subsequence there is a further subsequence on which $W_n/V_n$ converges to some $\rho\ge1$, and along it the probability in the lemma converges to $1-\Phi(z\sqrt\rho)\le1-\Phi(z)$. The second bound follows by applying the first to $-h$.
\end{proof}

The lemma covers one-sided limits at levels below one half, which is all that Proposition~3 needs, since it uses the level $\alpha/M<\tfrac12$.

The bound holds along every sequence of distributions that satisfies the conditions, so it is uniform over any class in which the moment bound, the variance bound, the compact set and the function $\varphi$ are common. Differences in cluster means make the variance estimator conservative. For group-specific probabilities, $X_{ng}$ contains the cluster's counts and sizes for each group, set to zero when the group is absent, and $h$ is a ratio or a difference of ratios; the average group sizes must then be bounded away from zero.

\section{Finite-sample comparisons}\label{app:finite}
\paragraph{Known history.}
For each count $x=0,\ldots,n$, let $\widehat C=x/n$, so that the plug-in interval is $[L(\widehat C)-f,\ U(\widehat C)-f]$. The projected interval replaces $\widehat C$ by the lower and upper limits of the two-sided 95 percent Clopper--Pearson interval. For the percentile bootstrap, the resampled count given $x$ is binomial with parameters $n$ and $\widehat C$; since both endpoints are nondecreasing in the count, their percentiles are the endpoints evaluated at the .025 and .975 quantiles of the resampled count. The sign test is the one-sided binomial test of Appendix~D. Each probability in Table~1 is the sum of the binomial probabilities of the counts for which the event occurs. For the local comparison in the text, $C=.4+2(.24/n)^{1/2}$. The limiting power of the sign test at $C=.4+h(.24/n)^{1/2}$ is $\Phi(h-\Phi^{-1}(.95))$, by the normal approximation to the binomial distribution.

\paragraph{Estimated history.}
Let $X_C,X_f,X_{a_i},X_{b_i}$, $i=1,2$, be independent binomial counts with $n$ trials and the indicated probabilities. Let $p_i^R$ be the one-sided Fisher exact $p$-value that compares $X_C$ with $X_{a_i}$, and $p_i^B$ the one that compares $X_{b_i}$ with $X_f$.

These $p$-values are valid under the one-sided null hypotheses. To see this, consider samples with counts $X$ and $Y$ and success probabilities $\theta_X\le\theta_Y$. Given $X+Y$, the $p$-value is the upper tail at $X$ of the hypergeometric distribution that applies when $\theta_X=\theta_Y$, and it is nonincreasing in $X$ and nondecreasing in $Y$. If both samples are generated from common uniform draws, raising $\theta_X$ to $\theta_Y$ can only raise $X$. The rejection probability is therefore largest at $\theta_X=\theta_Y$, where the $p$-value is valid conditionally on $X+Y$.

The one-sided projection uses lower limits for $C,b_1,b_2$ and upper limits for $a_1,a_2,f$, each at level $\alpha/6$. The projected interval uses two-sided limits for all six probabilities, each tail at level $\alpha/12$.

The sign test treats the two pairs separately, but when the pairs are similar, pooling them can raise power. If the effect is not beneficial, one of four statements holds: $C\le a_1$ and $C\le a_2$; $b_1\le f$ and $b_2\le f$; $C\le a_1$ and $b_2\le f$; or $C\le a_2$ and $b_1\le f$. The \emph{pooled test} rejects if all four are rejected. The first two statements are tested by comparing $X_C$ with $X_{a_1}+X_{a_2}$, and $X_{b_1}+X_{b_2}$ with $X_f$, using Fisher's exact test; by the argument above, the rejection probability is largest when the three probabilities are equal. For each of the last two statements, the two $p$-values use disjoint counts and are independent, so Fisher's combination $v(1-\log v)$ of their product $v$ is a valid $p$-value. Since at least one of the four statements is true when the effect is not beneficial, the pooled test has level $\alpha$.

Table~\ref{tab:designs} gives the parameter values and Table~\ref{tab:sim} the results. The pooled test is more powerful when the two historical ranks are close and both pairs are favorable, but it has almost no power when the first pair is unfavorable, so neither test dominates.

\begin{table}[!htbp]\centering\small
\caption{Designs with an estimated history}\label{tab:designs}
\footnotesize\setlength{\tabcolsep}{4pt}\begin{tabular}{lccccc}\toprule
Design & $(a_1,b_1)$ & $(a_2,b_2)$ & $C$ & $f$ & Lower end\\\midrule
Rank just below contact & $(.2,.1)$ & $(.4,.3)$ & $.4-1/n$ & $.2$ & $-.1$\\
Contact & $(.2,.1)$ & $(.4,.3)$ & $.4$ & $.2$ & $.1$\\
Rank above contact & $(.2,.1)$ & $(.4,.3)$ & $.4+1.5n^{-1/2}$ & $.2$ & $.1$\\
Benefit just below contact & $(.2,.25)$ & $(.4,.3)$ & $.4-1/n$ & $.2$ & $.05$\\
No benefit at the second pair & $(.2,.1)$ & $(.4,.2)$ & $.6$ & $.2$ & $0$\\
Small benefit at the second pair & $(.2,.1)$ & $(.4,.2+1.5n^{-1/2})$ & $.6$ & $.2$ & $1.5n^{-1/2}$\\
One of each & $(.2,.2)$ & $(.4,.3)$ & $.4-1/n$ & $.2$ & $0$\\
Similar pairs & $(.4-.3n^{-1/2},.3)$ & $(.4,.3)$ & $.4+1.5n^{-1/2}$ & $.2$ & $.1$\\\bottomrule
\end{tabular}
\par\smallskip\parbox{.95\linewidth}{\footnotesize\textit{Notes:} The last column is the lower end of the sharp interval. The effect is beneficial when it is positive.}
\end{table}

\begin{table}[!htbp]\centering\small
\caption{Frequency of declared benefits when the history is estimated}\label{tab:sim}
\begin{tabular}{lcccccccc}\toprule
&\multicolumn{4}{c}{$n=200$}&\multicolumn{4}{c}{$n=800$}\\
\cmidrule(lr){2-5}\cmidrule(lr){6-9}
Design & Int. & One & Sign & Pool & Int. & One & Sign & Pool\\\midrule
Rank just below contact & .000 & .000 & .009 & .000 & .000 & .000 & .019 & .000\\
Contact & .000 & .000 & .012 & .000 & .000 & .000 & .022 & .000\\
Rank above contact & .003 & .010 & .317 & .016 & .041 & .088 & .553 & .017\\
Benefit just below contact & .003 & .008 & .193 & .149 & .078 & .144 & .650 & .614\\
No benefit at the second pair & .000 & .000 & .018 & .001 & .000 & .000 & .020 & .000\\
Small benefit at the second pair & .046 & .102 & .633 & .043 & .106 & .184 & .700 & .001\\
One of each & .000 & .000 & .027 & .024 & .000 & .001 & .041 & .040\\
Similar pairs & .009 & .029 & .540 & .673 & .120 & .221 & .806 & .854\\
\bottomrule
\end{tabular}
\par\smallskip\parbox{.95\linewidth}{\footnotesize\textit{Notes:} Int.: projected interval. One: one-sided projection. Sign: sign test. Pool: pooled test. Nominal level .05; 40,000 replications; standard errors at most .0025. The coverage of the projected interval is between .995 and 1.}
\end{table}

\section{Medicaid applications}\label{app:medicaid}
\paragraph{Data.}
The rates come from the person files of the American Community Survey public-use microdata sample for each year \citep{CensusPUMS}. The population is the civilian noninstitutionalized population: we drop residents of institutional group quarters and members of the armed forces at work or with a job. A person is uninsured if the health insurance coverage recode reports no coverage. Rates use the person weights, and standard errors use the 80 replicate weights,
\[
s(\hat r)=\Bigl\{\tfrac{4}{80}\textstyle\sum_{m=1}^{80}(\hat r_m-\hat r)^2\Bigr\}^{1/2},
\]
where $\hat r_m$ is the rate under the $m$th replicate weight. The public-use sample is a subsample of the full survey, so its rates differ slightly from published ones: across the 90 state-years with published rates, the mean absolute difference is 0.2 points, and the standard errors are about a quarter larger. Table~\ref{tab:data} lists the estimates; rates for Kentucky, Indiana and Missouri enter only the Kentucky comparison below. Expansion dates are taken from the notes to Table A-3 of \citet{Census2019}. Indiana, Alaska and Maine also expanded within the sample window, but none of them borders a state that had not expanded by 2019.

The survey draws a new sample each year and samples each state separately \citep{CensusDesign2014}. An address cannot be selected again for five years, which induces slight negative dependence between years; we ignore it and treat estimates for different state-years as independent. The replicate-weight variance is the estimator recommended in the survey's design documentation, and we take its consistency from there; Lemma~D.1 covers the simpler case of independent clusters. Correlation between the population rates of different years does not affect this, because the inference conditions on each state-year rate.

\begin{table}[!htbp]\centering\footnotesize
\caption{Uninsured rates and standard errors from the microdata (percent)}\label{tab:data}
\setlength{\tabcolsep}{2.6pt}
\begin{tabular}{lcccccccccc}\toprule
 & 2010 & 2011 & 2012 & 2013 & 2014 & 2015 & 2016 & 2017 & 2018 & 2019\\\midrule
Louisiana & 17.71 & 17.53 & 16.62 & 16.78 & 14.50 & 12.04 & 10.17 & 8.29 & 7.93 & 8.89\\
 & (0.29) & (0.29) & (0.28) & (0.26) & (0.26) & (0.27) & (0.23) & (0.19) & (0.20) & (0.19)\\
Texas & 23.79 & 23.00 & 22.40 & 21.98 & 19.04 & 16.99 & 16.61 & 17.36 & 17.65 & 18.38\\
 & (0.16) & (0.15) & (0.16) & (0.16) & (0.12) & (0.14) & (0.14) & (0.13) & (0.14) & (0.16)\\
Mississippi & 18.10 & 17.69 & 17.13 & 16.93 & 14.44 & 12.57 & 11.75 & 12.04 & 12.25 & 12.89\\
 & (0.34) & (0.38) & (0.33) & (0.38) & (0.34) & (0.28) & (0.31) & (0.35) & (0.28) & (0.35)\\[2pt]
Montana & 16.75 & 18.65 & 18.17 & 16.58 & 13.53 & 11.48 & 8.30 & 9.06 & 8.05 & 8.27\\
 & (0.58) & (0.67) & (0.67) & (0.65) & (0.54) & (0.61) & (0.50) & (0.51) & (0.44) & (0.49)\\
Idaho & 17.79 & 15.59 & 15.95 & 16.10 & 13.35 & 11.25 & 10.29 & 10.77 & 11.13 & 10.42\\
 & (0.54) & (0.49) & (0.48) & (0.58) & (0.47) & (0.47) & (0.36) & (0.41) & (0.44) & (0.39)\\
Wyoming & 14.66 & 15.33 & 16.08 & 12.76 & 12.32 & 10.35 & 10.91 & 12.25 & 10.64 & 12.25\\
 & (0.75) & (0.88) & (0.73) & (0.62) & (0.68) & (0.79) & (0.68) & (0.87) & (0.63) & (0.79)\\
South Dakota & 11.75 & 11.52 & 10.63 & 12.30 & 9.91 & 11.08 & 8.21 & 9.13 & 9.28 & 9.50\\
 & (0.64) & (0.54) & (0.46) & (0.67) & (0.55) & (0.66) & (0.49) & (0.48) & (0.53) & (0.57)\\[2pt]
Virginia & 12.82 & 12.44 & 12.46 & 12.32 & 10.81 & 9.27 & 8.78 & 8.79 & 8.65 & 8.01\\
 & (0.19) & (0.20) & (0.18) & (0.20) & (0.23) & (0.22) & (0.18) & (0.17) & (0.18) & (0.18)\\
North Carolina & 16.83 & 16.29 & 16.42 & 15.53 & 13.09 & 11.23 & 10.40 & 10.65 & 10.75 & 11.33\\
 & (0.20) & (0.22) & (0.20) & (0.21) & (0.19) & (0.15) & (0.16) & (0.17) & (0.15) & (0.18)\\
Tennessee & 14.36 & 14.80 & 13.86 & 13.90 & 11.87 & 10.24 & 9.11 & 9.39 & 10.15 & 10.16\\
 & (0.21) & (0.21) & (0.25) & (0.23) & (0.21) & (0.21) & (0.16) & (0.22) & (0.23) & (0.21)\\
\bottomrule
\end{tabular}
\par\smallskip\parbox{.95\linewidth}{\footnotesize\textit{Notes:} Civilian noninstitutionalized population, American Community Survey public-use microdata, one-year files. Replicate-weight standard errors in parentheses.}
\end{table}

\paragraph{Inference.}
The simultaneous bands for a state's comparison are $\hat r\pm \kappa_T\,s(\hat r)$, where $\kappa_T=\Phi^{-1}\{(1+.95^{1/T})/2\}$ and $T$ is the number of rates used. This is the \v{S}id\'ak correction for $T$ independent estimates. Control-group bands average the limits for the individual states. For the sign test, the statistic for a year is the estimated difference divided by its standard error. The variance of a difference is the sum of the variances of its terms. All pre-expansion years enter the test, so $M=6$ for Louisiana and Montana and $M=9$ for Virginia. Table~\ref{tab:nodes} shows the comparisons with the latest years.

\begin{table}[!htbp]\centering\small
\caption{Sign test in 2019: comparisons with recent pre-expansion years}\label{tab:nodes}
\begin{tabular}{lcccccc}\toprule
& & \multicolumn{2}{c}{Control rate} & \multicolumn{2}{c}{Treated rate} & \\
\cmidrule(lr){3-4}\cmidrule(lr){5-6}
State & Year & Increase & $z$ & Decrease & $z$ & $\max(p^R,p^B)$\\\midrule
Louisiana & 2014 & $-1.10$ & $-4.19$ & 5.61 & 17.54 & 1.0000\\
 & 2015 & 0.86 & 3.47 & 3.15 & 9.64 & .0003\\
Montana & 2014 & $-1.14$ & $-2.37$ & 5.26 & 7.19 & .9910\\
 & 2015 & $-0.17$ & $-0.34$ & 3.21 & 4.10 & .6312\\
Virginia & 2015 & 0.01 & 0.07 & 1.27 & 4.52 & .4731\\
 & 2016 & 0.99 & 5.56 & 0.78 & 3.05 & .0012\\
 & 2017 & 0.72 & 3.68 & 0.79 & 3.20 & .0007\\
 & 2018 & 0.29 & 1.49 & 0.65 & 2.55 & .0684\\
\bottomrule
\end{tabular}
\par\smallskip\parbox{.92\linewidth}{\footnotesize\textit{Notes:} Changes from the year shown to 2019, in percentage points. The $p$-value for a state multiplies the smallest entry in the last column by the number of pre-expansion years. In all earlier years the control rate was higher than in 2019.}
\end{table}

\paragraph{Other years and single control states.}
Table~\ref{tab:variants} reports results for Louisiana in 2017--2019 and for each state with one control state at a time.

\begin{table}[!htbp]\centering\small
\caption{Alternative comparisons (percentage points)}\label{tab:variants}
\begin{tabular}{llcccc}\toprule
State, year & Control & Sharp interval & $\varepsilon_{\min}$ & Projected interval & $p$-value\\\midrule
Louisiana, 2017 & Average & $[-8.3,\,3.8]$ & 0.08 & $[-8.9,\,7.6]$ & 1.000\\
Louisiana, 2018 & Average & $[4.0,\,6.6]$ & 0.08 & $[-8.5,\,8.0]$ & 1.000\\
Louisiana, 2019 & Average & $[3.1,\,5.7]$ & 0.08 & $[-9.5,\,9.1]$ & .002\\
Louisiana, 2019 & Texas & $[3.1,\,5.7]$ & 0.08 & $[1.8,\,9.1]$ & $<.001$\\
Louisiana, 2019 & Mississippi & $[3.1,\,5.7]$ & 0.08 & $[-9.4,\,9.1]$ & 1.000\\
Montana, 2019 & Idaho & $[-8.3,\,4.2]$ & 1.04 & $[-9.7,\,8.3]$ & 1.000\\
Montana, 2019 & Wyoming & $[3.0,\,5.5]$ & 0.24 & $[-9.7,\,93.1]$ & .271\\
Montana, 2019 & South Dakota & $[-8.3,\,6.6]$ & 3.34 & $[-9.7,\,93.1]$ & 1.000\\
Virginia, 2019 & North Carolina & $[1.2,\,2.9]$ & 0.07 & $[-8.5,\,4.0]$ & .010\\
Virginia, 2019 & Tennessee & $[0.6,\,1.5]$ & 0.19 & $[-8.5,\,4.0]$ & .010\\
\bottomrule
\end{tabular}
\par\smallskip\parbox{.95\linewidth}{\footnotesize\textit{Notes:} Sharp intervals at the point estimates and the smallest allowance $\varepsilon_{\min}$. Projected upper ends near 93 come from the anchor at a rate of 100 percent. The $p$-values are for the sign test, without adjustment across rows. The two Virginia rows agree because the Virginia bands bind in both.}
\end{table}

\paragraph{Operating characteristics.}
The calculation in Section~6.3 treats the Louisiana history and its controls as the truth and sets the 2019 Louisiana rate to its estimate. Estimates are normal and independent across states and years, with the replicate standard errors. The control average has standard error equal to the root sum of squares of its states' errors, divided by two. The sign test uses all six pre-expansion years, with critical value $\Phi^{-1}(1-.05/6)$ for each one-sided statistic. One-sided projection uses a lower limit for the 2019 control rate and for each historical Louisiana rate, and an upper limit for each historical control rate and for the 2019 Louisiana rate, each at the \v{S}id\'ak level for 14 limits. Table~\ref{tab:operating} varies the 2019 control rate around its 2015 value, 14.78, below which the effect is not beneficial.

\begin{table}[!htbp]\centering\small
\caption{Frequency of declared benefits around the Louisiana contact}\label{tab:operating}
\begin{tabular}{lccccccc}\toprule
Control rate, 2019 & 14.53 & 14.77 & 14.78 & 15.08 & 15.38 & 15.64 & 15.94\\\midrule
Plug-in interval & .157 & .484 & .500 & .887 & .992 & 1.000 & 1.000\\
One-sided projection & .000 & .000 & .000 & .005 & .089 & .380 & .818\\
Sign test & .000 & .008 & .008 & .119 & .512 & .859 & .989\\
\bottomrule
\end{tabular}
\par\smallskip\parbox{.92\linewidth}{\footnotesize\textit{Notes:} 200,000 draws. Nominal level .05 for the sign test and one-sided projection. The effect is not beneficial in the first two columns. The sixth column is the estimated 2019 rate.}
\end{table}

\paragraph{Kentucky in 2014.}
Kentucky expanded in January 2014. We compare it first with Tennessee, which did not expand, and then with all four neighbors that had not expanded by January 2014: Indiana, Missouri, Tennessee and Virginia, equally weighted. The history is 2010--2013. The microdata uninsured rates for 2010--2013 are 15.2, 14.4, 13.6 and 14.4 percent in Kentucky and 14.4, 14.8, 13.9 and 13.9 percent in Tennessee; in 2014 they are 8.7 and 11.9 percent. Between 2010 and 2011 Tennessee's rate rose while Kentucky's fell, so the history violates (1), and an allowance of 0.41 points restores fit. The sharp interval is then $[-8.7,\,5.3]$. Tennessee's 2014 rate lies below every earlier value, as does the four-state average, so the lower end uses a counterfactual rate of zero and the sign test has $p=1$.

In this case a restriction on differential trends is more informative. Let $d_t$ be the Kentucky rate minus the control rate at date $t$, and let $s$ and $C$ be the counterfactual Kentucky rate and the actual control rate in 2014. In the spirit of \citet{RambachanRoth2023}, suppose that
\[
|(s-C)-d_{2013}|\le\lambda\max_{t<2013}|d_t-d_{2013}|
\]
for a constant $\lambda\ge0$. With $\lambda=0$ this is difference-in-differences. With Tennessee as the control it gives an estimate of 3.7 points and an interval of $[1.1,\,6.2]$ from 95 percent simultaneous bands. With $\lambda=.5$ the interval is $[-0.4,\,8.1]$, and it first includes zero at $\lambda=.38$. For given rates, the lower end of the range for $s-f$, where $f$ is the actual Kentucky rate, is concave in the rates and the upper end is convex, so the extremes over the bands occur at corners. With the four-state average as the control, the intervals are $[1.1,\,6.8]$ at $\lambda=0$ and $[-0.6,\,8.9]$ at $\lambda=.5$, and zero enters at $\lambda=.33$.

\section{Two designs in which history does not support a sign}\label{app:other}
\paragraph{A minimum-wage increase.}
New Jersey raised its minimum wage from \$7.25 to \$8.25 in January 2014. We use the state-level wage distributions of \citet{CengizEtAl2019}, with the hourly wage as the outcome and a threshold of \$15.25 in 2016 dollars. The controls are the 27 states with stable minimum wages in the four preceding quarters, equally weighted. Among six adoption dates and four thresholds, this design gives the most favorable lower bound. Even so, the history does not support a sign.

With a single earlier quarter the history fits trivially, and the interval at published values is $[-0.5,\,3.2]$. With two or four earlier quarters, the published distributions violate (1). The smallest allowances that restore fit are 4.1 and 4.6 percentage points, and the sign is preserved for allowances below 7.1 points; at an allowance of 5 points, the intervals are $[2.1,\,8.2]$ and $[2.1,\,4.2]$. Sampling error, however, removes the sign. Even with bands from the Current Population Survey only one quarter as wide as 95 percent joint bands, the lower end falls to $-4.2$. Since the allowance needed for fit is large relative to the estimated effect, this history does not support a conclusion.

\paragraph{A job-training experiment.}
In the National Supported Work sample of \citet{DehejiaWahba1999}, 185 people were assigned to job training and 260 to a control group, so the experiment provides a benchmark that does not depend on stability. We split participants by whether they had earnings in 1974 and use as outcome an indicator for 1978 earnings above a cutoff of zero or \$5,000. For both cutoffs, the only earlier pair we use is the share with zero earnings in 1975. Under stability, a pair at one threshold also bounds the counterfactual at another, and leaving out other 1975 thresholds can only widen the bounds.

Table~\ref{tab:nsw} shows the results. Among people without earnings in 1974, training reduced the share without earnings in 1978 by 14.8 points ($p=.014$ for Fisher's exact test, adjusted for four comparisons). The interval based on the history, $[-23.7,\,59.5]$, contains the experimental estimate but does not identify the sign, because the control share without earnings fell well below its 1975 value and no favorable rank is available. The sign test therefore has an adjusted $p$-value of one in all four comparisons.

\begin{table}[!htbp]\centering\small
\caption{National Supported Work: reductions in low earnings (percentage points)}\label{tab:nsw}
\begin{tabular}{llccc}\toprule
1974 earnings & 1978 cutoff & Interval from history & Experimental estimate & $p$-value\\\midrule
Positive & Zero & $[-22.2,\,74.1]$ & 0.2 & 1.000\\
Positive & \$5,000 & $[-53.7,\,42.6]$ & $-2.0$ & 1.000\\
Zero & Zero & $[-23.7,\,59.5]$ & 14.8 & .014\\
Zero & \$5,000 & $[-53.4,\,29.8]$ & 11.2 & .114\\\bottomrule
\end{tabular}
\par\smallskip\parbox{.92\linewidth}{\footnotesize\textit{Notes:} Intervals at sample proportions. Sample sizes are 65 control and 54 treated with positive 1974 earnings, and 195 and 131 with zero. The $p$-values refer to the experimental comparison and are multiplied by four.}
\end{table}

\begingroup\setstretch{1.05}
\bibliographystyle{apalike}
\bibliography{references}
\endgroup
\end{document}